\PassOptionsToPackage{unicode}{hyperref}
\PassOptionsToPackage{hyphens}{url}
\documentclass[
]{article}
\usepackage{xcolor}
\usepackage{amsmath,amssymb}
\usepackage{iftex}
\ifPDFTeX
  \usepackage[T1]{fontenc}
  \usepackage[utf8]{inputenc}
  \usepackage{textcomp} 
\else 
  \usepackage{unicode-math} 
  \defaultfontfeatures{Scale=MatchLowercase}
  \defaultfontfeatures[\rmfamily]{Ligatures=TeX,Scale=1}
\fi
\usepackage{lmodern}
\ifPDFTeX\else
\fi
\IfFileExists{upquote.sty}{\usepackage{upquote}}{}
\IfFileExists{microtype.sty}{
  \usepackage[]{microtype}
  \UseMicrotypeSet[protrusion]{basicmath} 
}{}
\makeatletter
\@ifundefined{KOMAClassName}{
  \IfFileExists{parskip.sty}{%
    \usepackage{parskip}
  }{
    \setlength{\parindent}{0pt}
    \setlength{\parskip}{6pt plus 2pt minus 1pt}}
}{
  \KOMAoptions{parskip=half}}
\makeatother
\usepackage{longtable,booktabs,array}
\usepackage{calc} 
\usepackage{etoolbox}
\makeatletter
\patchcmd\longtable{\par}{\if@noskipsec\mbox{}\fi\par}{}{}
\makeatother
\IfFileExists{footnotehyper.sty}{\usepackage{footnotehyper}}{\usepackage{footnote}}
\makesavenoteenv{longtable}
\usepackage{graphicx}
\makeatletter
\newsavebox\pandoc@box
\newcommand*\pandocbounded[1]{
  \sbox\pandoc@box{#1}%
  \Gscale@div\@tempa{\textheight}{\dimexpr\ht\pandoc@box+\dp\pandoc@box\relax}%
  \Gscale@div\@tempb{\linewidth}{\wd\pandoc@box}%
  \ifdim\@tempb\p@<\@tempa\p@\let\@tempa\@tempb\fi
  \ifdim\@tempa\p@<\p@\scalebox{\@tempa}{\usebox\pandoc@box}%
  \else\usebox{\pandoc@box}%
  \fi%
}

\usepackage{float}
\def\fps@figure{htbp}
\makeatother
\ifLuaTeX
  \usepackage{luacolor}
  \usepackage[soul]{lua-ul}
\else
  \usepackage{soul}
\fi
\usepackage{bookmark}
\IfFileExists{xurl.sty}{\usepackage{xurl}}{} 
\hypersetup{
  hidelinks,
  pdfcreator={LaTeX via pandoc}}

\author{}
\date{}

\begin{document}

\textbf{Clinically Motivated Frequency Constraints Improve
Transformer-Based EEG Classification of Dementia}

\textbf{Bryce Ma\textsuperscript{1}, Taida Li\textsuperscript{2}}

\textsuperscript{1} Ardrey Kell High School, Charlotte, North Carolina

\textsuperscript{2} Department of Machine Learning, University of North
Carolina at Charlotte, Charlotte, North Carolina

\textbf{Student Authors}

Bryce Ma, High School

\textbf{KEYWORDS:} EEG, dementia, Alzheimer's, transformers,
preprocessing

\textbf{OVERVIEW:} Deep learning models for dementia detection using electroencephalography (EEG) typically rely on broadband signals, including frequency components that may be irrelevant to dementia detection. We hypothesized that restricting the input signal to certain frequency bands which have been established to link to dementia would improve the model's performance. We discovered that a simple preprocessing step, applying a 1--13 Hz bandpass filter covering the delta, theta, and alpha bands, substantially improved performance over raw input signals, yielding a 9.6\% increase in subject-level macro F1.

\textbf{SUMMARY}

Traditional electroencephalography (EEG) analysis for dementia extracts
features from a few clinically established frequencies directly linked
to dementia and Alzheimer's disease. In contrast, deep learning achieves
better results but trains on the full broadband signal, including
frequencies that have no clinically established link to dementia. This
study intends to see if placing clinical methodology into deep learning
models would improve their accuracy. Using a transformer-based
classifier on the ADFTD dataset, a dataset containing 88 subjects who
were either healthy, had Alzheimer's disease, or had frontotemporal
dementia, we evaluated nine input conditions: the raw broadband signal;
each of the five canonical bands in isolation (delta, theta, alpha,
beta, and gamma); and three cumulative spans (1--8, 1--13, and 1--30
Hz). All isolated bands performed worse than the broadband input.
However, the cumulative 1--13 Hz span, which combines the delta, theta,
and alpha bands into a single input, outperformed the full broadband
signal on all four metrics, raising sample-level accuracy from 52.3\% to
54.0\% and macro-averaged F1 score from 49.1\% to 51.1\%. These results
suggest that the delta, theta, and alpha bands provide more accurate
readings when combined rather than on their own, and that limiting a
deep learning model using this span would be both a simple and effective
choice that improves performance.

\textbf{INTRODUCTION}

Electroencephalography, or EEG, is a test that records the electrical
activity of the brain through electrodes that are placed across the
scalp. It is inexpensive, safe, and widely available, making it a strong
tool that can be used for screening for neurodegenerative diseases such
as Alzheimer's disease (AD) and frontotemporal dementia (FTD). An EEG signal, when recorded, takes the form of a continuous waveform. It is
traditionally analyzed based on frequency content: a measurement of the speed and rhythm of the brain waves in hertz (Hz). The EEG spectrum is divided into five bands with different Hz ranges: delta (0.5--4 Hz),
theta (4--8 Hz), alpha (8--13 Hz), beta (13--30 Hz), and gamma (above 30
Hz).

A medical connection between these five bands and dementia is already
understood. Cognitive decline is associated with ``EEG slowing,'' which
is a shift in signal power that is more observed in slower ranges (1,
2). Dementia is known to be associated with increased power at lower
frequencies primarily in the delta and theta bands, an inconsistent
frequency in the alpha band, and less consistent changes in the beta and
gamma bands (1, 2). These changes are essential for diagnostics when
assessing EEGs (3), and lead to the many known elements of
neurodegenerative disease, such as cortical neuronal loss and reduced
cholinergic transmission.

Traditional EEG methods use this understanding of brain frequencies to
identify key factors, such as power within a band or the ratio between
band powers, and then feed them into a classifier. (2, 3, 5).For
example, band-power and coherence features are found before being fed to
a convolution-transformer network (5). Older methods are more
interpretable because each feature is scientifically backed, understood by the
clinician, and is placed there for scientifically-backed reasons.

In contrast, modern deep learning models such as Medformer, the model
which will be used for all tests, are trained on the entirety of the
frequency; despite this, modern models outperform the traditional
methods mentioned earlier (6). There are many types of deep learning
models currently being used for EEG classification: convolutional,
recurrent, and hybrid architectures (6), autoencoders (7), and more
recently, transformers for medical time series tests, such as Medformer
(8). Across tests, for all of these types of architecture, the
dominant preprocessing technique is a singular bandpass filter,
typically 0.5--45 Hz, with this frequency range then placed into the
model. However, the downside of consuming this broad signal is that it
includes frequencies with no known causal link to neurodegenerative
diseases, showing a clear gap in a model's use of clinical knowledge.
While a model may still achieve a good accuracy score, that score relies
on the use of non-clinically backed data, meaning a neurologist would
not consider it for diagnosis. (9)

For all tests, as mentioned before, we will be using Medformer (8), a
transformer which is adapted to a medical time series. Medformer divides
an input into short segments, embeds each of these segments, and then
conducts self-attention upon each of these segments to weigh the importance of
each of these segments relative to the others. 

Additionally, frequency bands are often used in studies with EEG; however, they
primarily serve a different purpose in these tests than they will be
utilized here. Typically, frequency bands are used for feature
engineering, where band powers, band-power ratios, and per-band
connectivity are found, with their quantities subsequently classified
(2,3,5). In this experiment, we treated frequency as an input to the model and varied it. We are not aware of any other comparisons of band-frequency input for deep model EEG classifiers for dementia and Alzheimer's disease. 

By understanding the fundamental gap between deep learning models and
more traditional EEG questions, an important question is raised: how
does applying clinical knowledge of the importance of certain bands to a
neural network change its performance? A bandpass filter removes all
brain signals outside a chosen frequency range. Potentially allowing us
to restrict a deep learning model to only look at certain ranges we know
matter for diagnosis. For example, by filtering However, recording to 1--13 Hz
using bandpass filters, we produced a waveform that retained delta,
theta, and alpha activity while suppressing all outside noise. While
restricting inputs removes information, which could make the model less
accurate, as information is being discarded. Much of what is removed is
noise and muscle activity; most of these signals occur at higher
frequency ranges that are generally not linked to neurodegenerative
disease. So restriction may, in fact, improve accuracy by denoising,
removing insignificant sections of brain wave activity.

We hypothesized that the main frequencies needed to determine if patients were normal, had AD, or had FTD with healthy controls are mainly located within lower frequency ranges, as these ranges are clinically linked to dementia. Therefore, restricting a transformer-based EEG classifier's input to these lower ranges would possibly improve its accuracy. To test this hypothesis, we compared the raw frequency signal to the canonical bands in isolation as well as three cumulative low-frequency spans. All experiments ran under the same constants, such as architecture, hyperparameters, and data splits across all five seeds
. All isolated bands performed worse than the
broadband input. However, the cumulative 1--13 Hz span, which combines
the delta, theta, and alpha bands into a single input, outperformed the
full broadband signal on all four metrics, raising sample-level accuracy
from 52.3\% to 54.0\% and the macro-averaged F1 score (macro-F1) from
49.1\% to 51.1\%. When synthesized into the subject level, where all samples determine a single prediction of normal, frontotemporal dementia, or Alzheimer's disease, that passband was raised from
60.0\% to 66.3\% and macro-F1 from 51.1\% to 60.7\%. Results suggest that the delta, theta, and alpha bands function to be more informative on diagnosis as a collective rather than alone. Restricting training input to 1--13 Hz can improve performance metrics solely in the preprocessing step by restricting the model to the frequency
ranges that are clinically associated with dementia.

\textbf{RESULTS}

\begin{figure}[H]
    \centering
    \includegraphics[width=0.85\linewidth,alt={Line graph of mean sample-level AUC-PR for the 1-4, 1-8, 1-13 and 1-30 Hz passbands and the unfiltered raw signal, with a plus or minus one standard deviation band.}]{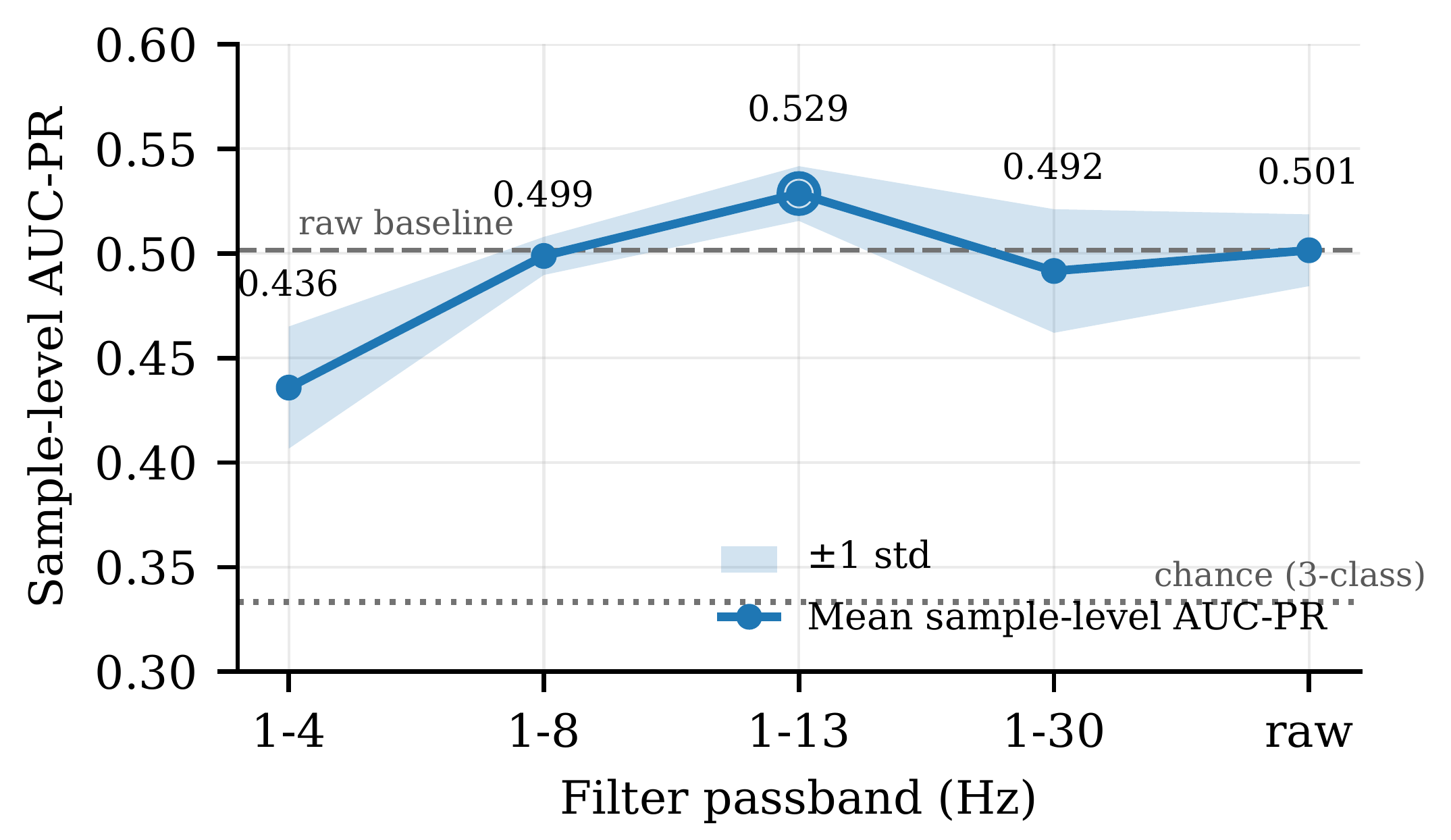}
    \vspace{-3mm}
    \caption{\textbf{Sample-level AUC-PR peaked at the 1--13
    Hz passband.} This analysis of sample-level AUC-PR shows the unfiltered 
    baseline (raw) represented as a dashed line across the graph.
    All points are the result of the
    averaging of scores across five random seeds (\emph{n} = 5); the
    light-blue band serves as ±1 standard deviation. The AUC-PR score achieves the maximum at the 1--13 Hz cumulative passband.}
    \label{fig:figure1}
\end{figure}

All experiments used Medformer (8) on the ADFTD dataset (10,
11) to obtain their results. We chose Medformer due to its strong
performance when compared to similar methods. Furthermore, we chose the
ADFTD dataset due to its common usage as a public dementia dataset. For
all tests, we used a bandpass filter to restrict the input to Medformer
to certain frequencies. {The nine input conditions contained the raw broadband signal, the five isolated canonical bands, and the three cumulative bands, which were 1-8 Hz, 1-13 Hz, and 1-30 Hz. The model was trained for each of the conditions with five random seeds, scoring the model on 14,648 one-second test samples from 19 samples, finding accuracy, macro-F1, and area under the receiver operating characteristic curve (AUROC), and area under the precision curve (AUC-PR). }

\emph{Every isolated band degraded performance}

{To begin, each of the five canonical bands performed worse than the raw frequency baseline. For example, the accuracy fell from 52.3\% to 43.9\% from raw to delta and 40.4\% for beta. The theta at 50.0\% was the best isolated band }

\emph{One cumulative span improved over broadband}

The cumulative spans proved to behave significantly differently from the isolated bands. The 1--13 Hz condition,
which is the delta, theta, and alpha bands together, exceeded
the raw baseline on all four metrics, raising accuracy from 52.3\% to
54.0\%, macro-F1 from 49.1\% to 51.1\%, AUROC from 68.0\% to 70.4\%, and
AUC-PR from 50.1\% to 52.9\% (\textbf{Table 1}). While the 1--13 Hz span was shown to be largely successful, using the
1--8 Hz and 1--30 Hz spans led to both being below the raw baseline.
{Performance shows an inverted U as the upper cutoff of the passband frequency increases}
(\textbf{Figure 1}). 

\begin{table}[H]
    \centering
    \vspace{-1mm}
    \begin{tabular}{@{}
      >{\raggedright\arraybackslash}p{(\linewidth - 8\tabcolsep) * \real{0.2885}}
      >{\centering\arraybackslash}p{(\linewidth - 8\tabcolsep) * \real{0.1779}}
      >{\centering\arraybackslash}p{(\linewidth - 8\tabcolsep) * \real{0.1779}}
      >{\centering\arraybackslash}p{(\linewidth - 8\tabcolsep) * \real{0.1779}}
      >{\centering\arraybackslash}p{(\linewidth - 8\tabcolsep) * \real{0.1779}}@{}}
    \toprule
    \textbf{Condition} & \textbf{Acc.} & \textbf{F1} & \textbf{AUROC} & \textbf{AUC-PR} \\
    \midrule
    Raw (broadband) & 52.3 ± 1.4 & 49.1 ± 0.9 & 68.0 ± 1.3 & 50.1 ± 1.7 \\
    \midrule
    \multicolumn{5}{@{}l@{}}{\emph{Isolated bands}} \\
    1--4 Hz (delta) & 43.9 ± 2.7 & 41.7 ± 2.6 & 60.2 ± 3.2 & 43.6 ± 2.9 \\
    4--8 Hz (theta) & 50.0 ± 0.7 & 47.2 ± 0.8 & 65.5 ± 0.8 & 47.1 ± 1.0 \\
    8--13 Hz (alpha) & 46.9 ± 2.0 & 44.5 ± 2.0 & 62.8 ± 3.0 & 44.2 ± 3.2 \\
    13--30 Hz (beta) & 40.4 ± 1.3 & 39.8 ± 1.9 & 56.8 ± 1.7 & 39.7 ± 2.6 \\
    30--45 Hz (gamma) & 47.8 ± 5.1 & 47.8 ± 4.9 & 65.4 ± 4.1 & 48.3 ± 5.6 \\
    \midrule
    \multicolumn{5}{@{}l@{}}{\emph{Cumulative spans}} \\
    1--8 Hz & 51.0 ± 1.6 & 48.7 ± 0.9 & 67.5 ± 0.9 & 49.9 ± 0.9 \\
    \textbf{1--13 Hz} & \textbf{54.0 ± 0.8} & \textbf{51.1 ± 1.9} &
    \textbf{70.4 ± 1.3} & \textbf{52.9 ± 1.3} \\
    1--30 Hz & 51.4 ± 2.8 & 47.5 ± 2.3 & 68.2 ± 1.8 & 49.2 ± 3.0 \\
    \bottomrule
    \end{tabular}
    \vspace{-2mm}
    \caption{\textbf{Sample-level performance (mean \% ± standard deviation
    over five seeds).} Best value per column in bold. All five isolated
    bands fall below the raw baseline on every metric. Raw = unfiltered
    broadband signal (0.5--45 Hz); Acc. = accuracy; F1 = macro-averaged F1
    score; AUROC = area under the receiver operating characteristic curve;
    AUC-PR = area under the precision-recall curve.}
    \vspace{-2mm}
    \label{tab:table1}
\end{table}

\emph{Consistency of the seed}

{For the strongest band, 1--13 Hz, the advancements over the raw frequency were relatively consistent across all five seeds. These improvements were +1.7\% accuracy, +2.0\% F1, +2.4\% AUROC, and +2.7\% across all seeds. Conversely, all canonical bands were consistently lower than the raw frequency.}

For 1–13 Hz, the gains over raw (+1.7 accuracy, +2.0 F1, +2.4 AUROC, +2.7
AUC-PR, in percentage points) were all present and relatively similar across all
five seeds for F1, AUROC, and AUC-PR, and on four of five seeds for accuracy.
The isolated bands showed the mirror image. Delta, theta, alpha, and beta each
lost to raw input on all five seeds; gamma lost on four of five and was more
variable, driven by one unusually strong run. The two flanking spans also fell
short, 1–8 Hz on three of five seeds and 1–30 Hz on two of five.

\emph{Subject-level results}

In subject-level results, the 1--13 Hz passband achieved the highest results and increased accuracy by 6.3 percentage points and macro-F1 by 9.6\% over the raw signal (\textbf{Table 2}).

\begin{table}[H]
    \centering
    \vspace{-2mm}
    \begin{tabular}{@{}
      >{\raggedright\arraybackslash}p{(\linewidth - 4\tabcolsep) * \real{0.3333}}
      >{\centering\arraybackslash}p{(\linewidth - 4\tabcolsep) * \real{0.3333}}
      >{\centering\arraybackslash}p{(\linewidth - 4\tabcolsep) * \real{0.3333}}@{}}
    \toprule
    \textbf{Metric} & \textbf{Raw} & \textbf{1--13 Hz} \\
    \midrule
    Accuracy & 60.0 ± 4.7 & 66.3 ± 6.0 \\
    Macro-F1 & 51.1 ± 7.5 & 60.7 ± 10.8 \\
    AUROC & 81.9 ± 1.6 & 82.4 ± 2.6 \\
    AUC-PR & 71.8 ± 2.0 & 71.6 ± 3.2 \\
    \bottomrule
    \end{tabular}
    \vspace{-2mm}
    \caption{\textbf{Subject-level performance after majority voting: raw
    vs. 1--13 Hz (mean \% ± standard deviation, five seeds).}
    Predictions pooled per subject by majority vote over that subject's
    samples. Accuracy and macro-F1 improve; the ranking metrics are
    unchanged. The gain is consistent seed to seed: 1--13 Hz improves on 5/5
    seeds for macro-F1 and 4/5 for accuracy.}
    \label{tab:table2}
\end{table}

\textbf{Experiments}

\emph{Dataset}

ADFTD (10, 11), an open-access dataset of resting-state, eyes-closed
EEG recordings from healthy controls (HC), AD patients, and FTD
patients, was used for all experiments. Recordings used a 19-channel
10--20 electrode montage; the raw recordings were sampled at 500 Hz, and
the preprocessed version used here was resampled to 256 Hz, with the
dataset's own 0.5--45 Hz bandpass filtering already applied. Each
recording was divided into non-overlapping one-second windows (256 time
points at 256 Hz), referred to here as samples; these were the units the
classifier consumed. This yielded 40,446 training, 14,658 validation,
and 14,648 test samples. A fixed subject-wise split was applied
independently within each diagnostic class (60\% train, 20\% validation,
20\% test), so that no subject contributed samples to more than one
split (\textbf{Table 3}). Of the 88 subjects (29 HC, 23 FTD, 36 AD),
the held-out test set contained 19 subjects (6 HC, 5 FTD, 8 AD). The
AD group was somewhat over-represented in the test split, which is why
macro-averaged F1 and AUC-PR were reported alongside accuracy:
macro-averaging weights each class equally, so performance cannot be
inflated by the majority class alone.

\emph{Model and training}

The transformer Medformer (8) was used for all experiments, with all
architecture parameters held constant across tests; the only factor that
differed was the input frequency. All Models were trained with the Adam
optimizer, a learning rate of 1 × 10\textsuperscript{−4}, a batch size
of 128, and dropout of 0.1 for up to 100 epochs with early stopping
(patience 10) on validation loss, and the checkpoint with the best
validation loss was evaluated. Notably, each frequency variation was
trained with the same five seeds.

\emph{Frequency filtering conditions}

Nine input conditions in three families were evaluated. The baseline
was the unfiltered broadband signal (the dataset default, 0.5--45 Hz).
The isolated bands took each canonical band on its own---delta (1--4
Hz), theta (4--8 Hz), alpha (8--13 Hz), beta (13--30 Hz), and gamma
(30--45 Hz). The delta condition began at 1 Hz rather than the
conventional 0.5 Hz because every filter used a 1 Hz lower cutoff, a
standard choice for suppressing slow drift and electrode artifacts in
EEG analysis. The gamma filter was implemented with its upper cutoff at
128 Hz, but because the dataset was already bandpass filtered to 0.5--45
Hz, its effective passband was 30--45 Hz, and it is reported as such.
The cumulative spans instead retained everything from 1 Hz up to a
progressively higher cutoff---1--8 Hz (delta and theta), 1--13 Hz
(adding alpha), and 1--30 Hz (adding beta)---so that adjacent bands were
combined rather than separated. All filters were zero-phase fourth-order
Butterworth bandpass filters applied identically to the training,
validation, and test splits. This filter keeps a chosen range of
frequencies while removing the rest, without distorting their relative
strength or shifting them in time.

\emph{Evaluation protocol}

Two levels of evaluation were reported. Sample-level metrics scored
each sample independently and served as the primary results, following
the convention in the field. Accuracy, macro-F1, AUROC, and AUC-PR were
reported, each as a mean ± standard deviation over the five seeds.
Each filtered condition was compared against the raw baseline by
counting the seeds in which it outperformed the baseline.
Subject-level metrics aggregated all of a subject's sample
predictions into a single prediction by majority vote, with ties broken
by mean predicted probability, and the same four metrics were computed
on these aggregated predictions. Subject-level evaluation reflects the
eventual clinical use case but rests on only 19 test subjects, so its
estimates are correspondingly noisier.

\begin{table}[H]
    \centering
    \begin{tabular}{@{}
      >{\raggedright\arraybackslash}p{(\linewidth - 8\tabcolsep) * \real{0.3376}}
      >{\centering\arraybackslash}p{(\linewidth - 8\tabcolsep) * \real{0.1656}}
      >{\centering\arraybackslash}p{(\linewidth - 8\tabcolsep) * \real{0.1656}}
      >{\centering\arraybackslash}p{(\linewidth - 8\tabcolsep) * \real{0.1656}}
      >{\centering\arraybackslash}p{(\linewidth - 8\tabcolsep) * \real{0.1656}}@{}}
    \toprule
    \textbf{Class} & \textbf{Total} & \textbf{Train} & \textbf{Val} & \textbf{Test} \\
    \midrule
    HC (healthy control) & 29 & 17 & 6 & 6 \\
    FTD & 23 & 13 & 5 & 5 \\
    AD & 36 & 21 & 7 & 8 \\
    \midrule
    \textbf{Total} & \textbf{88} & \textbf{51} & \textbf{18} & \textbf{19} \\
    \bottomrule
    \end{tabular}
    \caption{\textbf{ADFTD composition and subject-wise split.} Number
    of subjects in each class and split.} The 60/20/20 split was applied
    independently within each class using a fixed seed. No subject appears
    in more than one split. HC = healthy control; FTD = frontotemporal
    dementia; AD = Alzheimer's disease; Val = validation.
    \
    \label{tab:table3}
\end{table}

\textbf{DISCUSSION}

When restricting an EEG's inputs to only certain ranges, seeing how
using more clinically motivated frequency ranges would change the
model's accuracy score, we saw that results would fluctuate greatly
based on the restriction used. Each one of the five groups of bands used
in isolation performed worse than the unfiltered frequency. However, one
cumulative span, 1--13 Hz, outperformed the raw input on all four
metrics tested. Compared to the larger input, the 1--13 Hz span raised
sample-level accuracy from 52.3\% to 54.0\% and macro-F1 from 49.1\% to
51.1\% (\textbf{Figure 1}, \textbf{Table 1}). These results supported
our hypothesis solely for the 1--13 HZ range, with narrower spans such
as the 1--4 Hz and 1--8 Hz spans both falling below the baseline created
by the broadband. Likely because they lacked the info given by other
frequency spans.

{As shown, this preprocessing step furthers two goals of EEG classification. Restricting the input to 1--13 Hz improves the measured performance while simultaneously backing the model with clinical data.}

{The improvement in measured performance seemed substantial, roughly two percentage points across the majority of tests. It should be noted that all tests were done using a single architecture, so generalization to non-transformer models such as convolutional ones is not tested.} {Additionally, we did not examine nearby cutoffs such as 1–12 or 1–14
Hz; while we show that 1--13 Hz is more effective than raw, we do not claim it is strictly the strongest possible bandpass. Lastly, this study was run on a singular, 88-subject dataset, meaning that the sample size is relatively small. Meaning the preprocessing success on a broader population is untested }

In future studies we would like to see the extent of this finding: the same
nine-condition bandpass comparison on other architectures and further dementia
datasets, a finer cutoff sweep to check whether 13 Hz is optimal, and an
attribution analysis of whether the low-frequency bands carry diagnostic
information jointly rather than individually.

Additionally, we believe further research within the preprocessing step
of deep model classification is necessary. {Current research on} EEG
classification focuses largely on building and modifying models. Yet,
one form of preprocessing optimization done in this study was able to
increase all four metrics measured. There is likely further optimization
to be made in preprocessing that has not yet been explored.

\textbf{REFERENCES}

1. Jeong, Jaeseung. ``EEG Dynamics in Patients with Alzheimer's
Disease.'' \emph{Clinical Neurophysiology}, vol. 115, no. 7, July 2004,
pp. 1490--1505. https://doi.org/10.1016/j.clinph.2004.01.001.

2. Dauwels, Justin, et al. ``Diagnosis of Alzheimer's Disease from EEG
Signals: Where Are We Standing?'' \emph{Current Alzheimer Research},
vol. 7, no. 6, 2010, pp. 487--505.
https://doi.org/10.2174/156720510792231720.

3. Bennys, K., et al. ``Diagnostic Value of Quantitative EEG in
Alzheimer's Disease.'' \emph{Neurophysiologie Clinique}, vol. 31, no. 3,
June 2001, pp. 153--160. https://doi.org/10.1016/S0987-7053(01)00254-4.

4. Hampel, Harald, et al. ``The Cholinergic System in the
Pathophysiology and Treatment of Alzheimer's Disease.'' \emph{Brain},
vol. 141, no. 7, July 2018, pp. 1917--1933.
https://doi.org/10.1093/brain/awy132.

5. Miltiadous, Andreas, et al. ``DICE-Net: A Novel
Convolution-Transformer Architecture for Alzheimer Detection in EEG
Signals.'' \emph{IEEE Access}, vol. 11, 2023, pp. 71840--71858.
https://doi.org/10.1109/ACCESS.2023.3294618.

6. Roy, Yannick, et al. ``Deep Learning-Based Electroencephalography
Analysis: A Systematic Review.'' \emph{Journal of Neural Engineering},
vol. 16, no. 5, Oct. 2019. https://doi.org/10.1088/1741-2552/ab260c.

7. Tsinalis, Orestis, et al. ``Automatic Sleep Stage Scoring Using
Time-Frequency Analysis and Stacked Sparse Autoencoders.'' \emph{Annals
of Biomedical Engineering}, vol. 44, no. 5, 2016, pp. 1587--1597.
https://doi.org/10.1007/s10439-015-1444-y.

8. Wang, Yihe, et al. ``Medformer: A Multi-Granularity Patching
Transformer for Medical Time-Series Classification.'' \emph{Advances in
Neural Information Processing Systems}, vol. 37, 2024, pp. 36314--36341.
https://doi.org/10.52202/079017-1145.

9. Caruana, Rich, et al. ``Intelligible Models for HealthCare:
Predicting Pneumonia Risk and Hospital 30-Day Readmission.''
\emph{Proceedings of the 21st ACM SIGKDD International Conference on
Knowledge Discovery and Data Mining}, Aug. 2015, pp. 1721--1730.
https://doi.org/10.1145/2783258.2788613.

10. Miltiadous, Andreas, et al. ``A Dataset of Scalp EEG Recordings of
Alzheimer's Disease, Frontotemporal Dementia and Healthy Subjects from
Routine EEG.'' \emph{Data}, vol. 8, no. 6, 27 May 2023.
https://doi.org/10.3390/data8060095.

11. ``A Dataset of EEG Recordings from: Alzheimer's Disease,
Frontotemporal Dementia and Healthy Subjects.'' \emph{OpenNeuro},
dataset ds004504. https://openneuro.org/datasets/ds004504. Accessed
{[}day month year{]}.

\end{document}